\documentclass{article}
\usepackage{spconf,amsmath,graphicx,hyperref, booktabs, multirow}
\usepackage{xcolor}
\usepackage{float}
\usepackage{flushend}
\usepackage{orcidlink}
\definecolor{dpos}{RGB}{0,110,60}
\definecolor{dneg}{RGB}{190,30,30}

\title{RSC-Toolkit: Toward Unified and Reproducible Evaluation of Respiratory Sound Classification}
\name{Doyoung Kwon\orcidlink{0009-0006-3656-4483}$^{1}$\thanks{\hspace{-1em}$^{\dagger}$Corresponding author. This work was supported by the National Research Foundation of Korea(NRF) grant funded by the Korea government(MSIT) (Grant no. RS-2026-25597263), and by the ANCHOR program through the Jeonbuk ANCHOR Center, funded by the Ministry of Education(MOE) and the Jeonbuk State, Republic of Korea (2026-ANCHOR-13-WKU).}, Miika Toikkanen\orcidlink{0009-0003-8395-0799}$^{2}$, Jaesin Ahn\orcidlink{0000-0002-6403-0802}$^{3}$, Taewon Park\orcidlink{0009-0000-5384-5865}$^{2}$, Kyunghoon Kim\orcidlink{0000-0002-0707-6839}$^{4}$, June-Woo Kim\orcidlink{0000-0003-0111-300X}$^{1\dagger}$}

\address{$^{1}$Wonkwang University, South Korea $^{2}$RSC LAB, MODULABS, South Korea \\ $^{3}$Hanbat National University, South Korea $^{4}$Seoul National University Bundang Hospital, South Korea\\
\small\texttt{entropy0437@gmail.com, kaen2891@wku.ac.kr}}
\begin{document}
%\ninept
%
\maketitle
\begin{abstract}

Respiratory sound classification (RSC) has continued to evolve through advances in methods and models. However, inconsistencies across experimental protocols make it difficult to accurately assess research progress and limit the reproducibility of reported results. To address this issue, we introduce RSC-Toolkit, which aims to standardize model training, evaluation, and cross-dataset comparison under a unified experimental framework. Using the toolkit, we benchmark 35 model configurations on ICBHI and SPRSound, including zero-shot transfer from ICBHI to SPRSound. For directly comparable published results, the median absolute reproduction gap is 0.85 percentage points. Relative method rankings change under cross-dataset evaluation, suggesting that stronger ICBHI performance does not consistently imply better transfer. We release the source code, experimental configurations, and usage examples to support reproducible evaluation on public benchmarks and researchers' own datasets.

\end{abstract}

% Miikas overall comments

% We still don’t have descriptions of why certain methods were included in the benchmark. If nothing better, just stating somewhere that we adapt the results from latest research, or those who used ICBHI etc. is fine.
% -> okay, current relative conference or something like that.. will fix soon
% Earlier there was claim about ICBHI patient overlap claim. It has been removed, why? Was it a false alarm?
% -> we just define this issue as following 60--40 split

% At end standardize terms:
% - method--backbone configurations vs model configurations — choose one based on context
% - \(S_c\) rather than alternating heavily between “Score” and \(S_c\)
% - cross-dataset performance/generalization rather than alternating with “transfer” unless describing the actual ICBHI→SPRSound task
% present tense for table results: achieves, obtains, reports
% use indicates/suggests rather than shows for interpretive conclusions unless statistically demonstrated
% -> okay, will fix soon 

%
\section{Introduction}
\label{sec:intro}
Respiratory sound classification (RSC) aims to identify normal and abnormal sound patterns in recordings collected with an electronic stethoscope. 
Sounds such as crackles and wheezes are commonly associated with a range of underlying abnormalities and can support clinical respiratory assessment~\cite{kim2021respiratory}. Public datasets, including ICBHI 2017~\cite{rocha2017alpha} and the pediatric SPRSound dataset~\cite{zhang2022sprsound}, have supported the development of a number of RSC methods. These include pretrained convolutional models, Transformer models, and state space models~\cite{bae2023patch, kim2024stethoscope, shridhar2026lung, kim2026quality}, data augmentation~\cite{kim2024repaugment, ge2025lungmix}, and learning approaches that incorporate additional context about the patient or recording environment~\cite{kim2024stethoscope, moummad2023pretraining, kim2024bts, jeong2025patient, toikkanen2025improving, koo2026empowering, kim2026meta, koo2026mitigating}. More recent studies have explored audio foundation models pretrained on large sound collections~\cite{zhang2024towards, niizumi2024masked, niizumi2025towards} and parameter-efficient adaptation methods~\cite{xiao2024lungadapter, dong2025low}.

Consistent and reproducible evaluation has received less attention, making comparisons between methods difficult. 
%Results on the same dataset may use different training and test splits
Even when evaluated on the same dataset, studies may use different training and test splits~\cite{gairola2021respirenet, he2024multi, dong2025adaptive, chen2026attentive}. 
Studies also differ in whether they use binary or multiclass evaluation: in binary evaluation, predicting any abnormal category for an abnormal sample is counted as correct, whereas multiclass evaluation requires the specific abnormal category to be predicted correctly~\cite{bae2023patch}. %multiclass evaluation requires the specific abnormal category among several to count as correct~\cite{bae2023patch}.
Studies may also evaluate on previously seen or unseen patients, as reflected in SPRSound’s intra-patient and inter-patient test sets~\cite{zhang2022sprsound}.
Checkpoint-selection protocols also differ across studies, with some methods using a validation set and others selecting models based on test-set performance, further limiting direct comparison~\cite{bae2023patch, koo2026mitigating}.
These differences complicate the interpretation of reported improvements. 
Reproducibility is further limited when preprocessing or training procedures are not completely specified, requiring additional reconstruction.

Moreover, performance measured on a single benchmark provides limited evidence of generalization to other recording conditions. ICBHI and SPRSound differ in patient populations, recording devices, and annotation practices~\cite{rocha2017alpha, zhang2022sprsound}. 
%Model rankings 
Relative performance may therefore differ across datasets. Cross-dataset evaluation provides a complementary assessment by testing a trained model on another dataset without further training. %Differences in annotated sound categories must also be considered.
Such evaluation must also account for differences in annotated sound categories across datasets.

In this work, we present a large-scale reproducibility study to help harmonize RSC evaluation. To this end, we introduce RSC-Toolkit, which integrates existing methods and their experimental procedures into a shared workflow. We reproduce published ICBHI results, evaluate the implemented methods on SPRSound, and examine transfer from ICBHI to SPRSound using a common four-class label mapping. Method-specific settings and dataset adaptations are documented to make the conditions behind each result explicit. The toolkit also allows researchers to apply the included methods to their own datasets.

We benchmark 35 method--backbone configurations with five independent runs per evaluated setting to assess the reproducibility of published RSC results. We identify differences in data splits, metrics, and experimental procedures that limit direct comparison, and examine differences in relative performance across datasets, indicating that stronger ICBHI performance does not consistently imply stronger cross-dataset generalization. All source code, experimental configurations, and usage examples are available at \url{https://github.com/RSC-Toolkit/RSC-Toolkit}.

\definecolor{dpos}{RGB}{0,110,60}
\definecolor{dneg}{RGB}{190,30,30}

\begin{table*}[!t]
\centering
\caption{Published and RSC-Toolkit results on ICBHI. Toolkit results use the official 60/40 split and four-class scoring, reported as mean $\pm$ SD over five runs. $\Delta S_c = S_c^{\mathrm{toolkit}} - S_c^{\mathrm{published}}$. \textbf{Best} and \underline{second-best} results in each metric column.}
\label{table1}

\footnotesize
\renewcommand{\arraystretch}{1}
\setlength{\tabcolsep}{3pt}

\resizebox{\ifdim\width>\linewidth\linewidth\else\width\fi}{!}{%
\begin{tabular}{cllclccccccc}
\toprule
& \multirow{2}{*}{Method}
& \multirow{2}{*}{Architecture}
& \multirow{2}{*}{Pretraining}
& \multirow{2}{*}{Venue}
& \multicolumn{3}{c}{Published}
& \multicolumn{3}{c}{RSC-Toolkit}
& \multirow{2}{*}{$\Delta S_c$} \\
\cmidrule(lr){6-8}
\cmidrule(lr){9-11}
& & & & &
$S_p$ & $S_e$ & $S_c$ &
$S_p$ & $S_e$ & $S_c$ & \\
\midrule

% Fine-tuning
\multirow{8}{*}{\rotatebox[origin=c]{90}{\scriptsize\textbf{Fine-tuning}}}
& Fine-tuning~\cite{bae2023patch}
& ResNet34 & IN & \textit{IS'23}
& 71.40 & 39.00 & 55.20
& 76.29${}_{\pm7.40}$ & 33.85${}_{\pm7.33}$ & 55.07${}_{\pm0.40}$
& \textcolor{dneg}{$-0.13$} \\

& Fine-tuning~\cite{bae2023patch}
& AST & IN\,+\,AS & \textit{IS'23}
& 77.14 & 41.97 & 59.55
& 76.15${}_{\pm3.26}$ & 43.45${}_{\pm2.82}$ & 59.80${}_{\pm0.55}$
& \textcolor{dpos}{$+0.25$} \\

& Patch-Mix CE~\cite{bae2023patch}
& AST & IN\,+\,AS & \textit{IS'23}
& 76.87 & 42.04 & 59.46
& 78.77${}_{\pm4.61}$ & 40.48${}_{\pm4.21}$ & 59.62${}_{\pm0.41}$
& \textcolor{dpos}{$+0.16$} \\

& Fine-tuning~\cite{kim2024stethoscope}
& ResNet18 & IN & \textit{ICASSP'24}
& 74.72 & 33.95 & 54.33
& 76.74${}_{\pm3.99}$ & 32.00${}_{\pm4.04}$ & 54.37${}_{\pm0.16}$
& \textcolor{dpos}{$+0.04$} \\

& Fine-tuning~\cite{kim2024stethoscope}
& EffNet-B0 & IN & \textit{ICASSP'24}
& 73.48 & 39.24 & 57.46
& 76.10${}_{\pm5.91}$ & 35.16${}_{\pm4.89}$ & 55.63${}_{\pm0.65}$
& \textcolor{dneg}{$-1.83$} \\

& Fine-tuning~\cite{kim2024stethoscope}
& CNN6 & AS & \textit{ICASSP'24}
& 80.13 & 35.91 & 58.10
& 80.10${}_{\pm6.70}$ & 35.46${}_{\pm6.20}$ & 57.78${}_{\pm1.02}$
& \textcolor{dneg}{$-0.32$} \\

& Fine-tuning~\cite{kim2024bts}
& CLAP & LA & \textit{IS'24}
& 80.85 & 44.67 & 62.56
& 80.25${}_{\pm2.94}$ & 45.27${}_{\pm4.65}$ & 62.76${}_{\pm1.15}$
& \textcolor{dpos}{$+0.20$} \\

& Fine-tuning~\cite{jeong2025patient}
& BEATs & AS & \textit{IS'25}
& 78.77 & 48.21 & 63.49
& 79.95${}_{\pm3.04}$ & 47.22${}_{\pm2.06}$ & 63.59${}_{\pm0.85}$
& \textcolor{dpos}{$+0.10$} \\
\midrule

% Data augmentation
\multirow{2}{*}{\rotatebox[origin=c]{90}{\scriptsize\textbf{Aug.}}}
& RespireNet (CBA+BRC)~\cite{gairola2021respirenet}
& ResNet34 & IN & \textit{EMBC'21}
& 71.80 & 39.60 & 55.70
& 72.39${}_{\pm2.07}$ & 40.36${}_{\pm2.62}$ & 56.37${}_{\pm1.55}$
& \textcolor{dpos}{$+0.67$} \\

& Domain Transfer~\cite{wang2022domain}
& ResNeSt-IBN & IN & \textit{ICASSP'22}
& 70.40 & 40.20 & 55.30
& 72.26${}_{\pm4.59}$ & 40.73${}_{\pm4.96}$ & 56.50${}_{\pm0.60}$
& \textcolor{dpos}{$+1.20$} \\
\midrule

% Contrastive and auxiliary learning
\multirow{15}{*}{\rotatebox[origin=c]{90}{\scriptsize\textbf{Contrastive / auxiliary learning}}}
& Patch-Mix CL~\cite{bae2023patch}
& AST & IN\,+\,AS & \textit{IS'23}
& 81.66 & 43.07 & 62.37
& 76.63${}_{\pm4.33}$ & 44.72${}_{\pm4.97}$ & 60.68${}_{\pm0.62}$
& \textcolor{dneg}{$-1.69$} \\

& M-SCL~\cite{moummad2023pretraining}
& CNN6 & AS & \textit{WASPAA'23}
& 76.93 & 39.15 & 58.04
& 72.41${}_{\pm2.67}$ & 38.52${}_{\pm2.41}$ & 55.47${}_{\pm0.59}$
& \textcolor{dneg}{$-2.57$} \\

& SG-SCL~\cite{kim2024stethoscope}
& AST & IN\,+\,AS & \textit{ICASSP'24}
& 79.87 & 43.55 & 61.71
& 78.47${}_{\pm4.83}$ & 43.33${}_{\pm4.93}$ & 60.90${}_{\pm0.45}$
& \textcolor{dneg}{$-0.81$} \\

& SG-SCL~\cite{kim2024stethoscope}
& ResNet18 & IN & \textit{ICASSP'24}
& 75.58 & 34.63 & 55.10
& 79.32${}_{\pm1.89}$ & 29.31${}_{\pm2.67}$ & 54.31${}_{\pm0.63}$
& \textcolor{dneg}{$-0.79$} \\

& SG-SCL~\cite{kim2024stethoscope}
& EffNet-B0 & IN & \textit{ICASSP'24}
& 81.58 & 33.85 & 57.72
& 78.54${}_{\pm3.51}$ & 35.14${}_{\pm1.86}$ & 56.84${}_{\pm0.99}$
& \textcolor{dneg}{$-0.88$} \\

& SG-SCL~\cite{kim2024stethoscope}
& CNN6 & AS & \textit{ICASSP'24}
& 78.16 & 38.05 & 58.11
& 82.43${}_{\pm2.30}$ & 32.03${}_{\pm2.57}$ & 57.23${}_{\pm0.73}$
& \textcolor{dneg}{$-0.88$} \\

& BTS~\cite{kim2024bts}
& CLAP & LA & \textit{IS'24}
& 81.40 & 45.67 & 63.54
& 80.67${}_{\pm1.14}$ & 47.15${}_{\pm0.85}$ & 63.91${}_{\pm0.87}$
& \textcolor{dpos}{$+0.37$} \\

& PAFA~\cite{jeong2025patient}
& BEATs & AS & \textit{IS'25}
& 82.05 & 47.63 & \underline{64.84}
& 79.53${}_{\pm3.72}$ & \underline{49.84}${}_{\pm3.15}$ & \textbf{64.68}${}_{\pm0.79}$
& \textcolor{dneg}{$-0.16$} \\

& Lung-SRAD~\cite{shridhar2026lung}
& DASS & AS & \textit{IS'26}
& 79.53 & \underline{49.42} & 64.48
& 77.44${}_{\pm2.43}$ & 47.54${}_{\pm1.99}$ & 62.49${}_{\pm1.04}$
& \textcolor{dneg}{$-1.99$} \\

& QLung~\cite{kim2026quality}
& AST & IN\,+\,AS & \textit{IS'26}
& 81.90 & 42.12 & 62.01
& 82.85${}_{\pm5.27}$ & 38.78${}_{\pm4.60}$ & 60.81${}_{\pm0.69}$
& \textcolor{dneg}{$-1.20$} \\

& QLung~\cite{kim2026quality}
& CLAP & LA & \textit{IS'26}
& 81.98 & 44.81 & 63.39
& 78.94${}_{\pm2.82}$ & 45.22${}_{\pm2.29}$ & 62.08${}_{\pm0.79}$
& \textcolor{dneg}{$-1.31$} \\

& BTS-CARD~\cite{koo2026empowering}
& CLAP+TinyBERT & LA & \textit{ICASSP'26}
& \underline{84.42} & 44.83 & 64.63
& 81.30${}_{\pm1.62}$ & 46.20${}_{\pm1.38}$ & 63.75${}_{\pm0.50}$
& \textcolor{dneg}{$-0.88$} \\

& AMS-D~\cite{chen2026attentive}
& AST & IN\,+\,AS & \textit{ICASSP'26}
& 74.16 & 60.92 & 67.54\textsuperscript{2}
& 75.19${}_{\pm4.02}$ & 42.58${}_{\pm2.49}$ & 58.88${}_{\pm1.79}$
& -- \\

& PC-MCL~\cite{jeong2026pc}
& AST & IN\,+\,AS & \textit{ICASSP'26}
& 78.54 & 46.05 & 62.30
& 77.47${}_{\pm4.88}$ & 45.71${}_{\pm4.23}$ & 61.59${}_{\pm0.43}$
& \textcolor{dneg}{$-0.71$} \\

& PC-MCL~\cite{jeong2026pc}
& BEATs & AS & \textit{ICASSP'26}
& 79.04 & \textbf{51.71} & \textbf{65.37}
& 75.12${}_{\pm4.45}$ & \textbf{53.10}${}_{\pm2.96}$ & \underline{64.11}${}_{\pm0.87}$
& \textcolor{dneg}{$-1.26$} \\
\midrule

% Foundation models and parameter-efficient fine-tuning
\multirow{7}{*}{\rotatebox[origin=c]{90}{\scriptsize\textbf{FM / PEFT}}}
& LungAdapter~\cite{xiao2024lungadapter}
& AST+Adapter & IN\,+\,AS & \textit{IS'24}
& 80.43 & 44.37 & 62.40
& 73.41${}_{\pm4.63}$ & 45.05${}_{\pm4.09}$ & 59.23${}_{\pm0.39}$
& \textcolor{dneg}{$-3.17$} \\

& OPERA-CT (frozen)~\cite{zhang2024towards}%~\cite{niizumi2025assessing}
& OPERA-CT & Resp & \textit{NeurIPS'24}
& 79.09 & 18.86 & 48.97
& \textbf{84.64}${}_{\pm14.16}$ & 16.09${}_{\pm13.68}$ & 50.36${}_{\pm0.66}$
& \textcolor{dpos}{$+1.39$} \\

& OPERA-CT (fine-tuning)~\cite{zhang2024towards}
& OPERA-CT & Resp & \textit{NeurIPS'24}
& -- & -- & --
& 67.63${}_{\pm8.04}$ & 27.07${}_{\pm8.28}$ & 47.35${}_{\pm0.99}$
& -- \\

& M2D (base)~\cite{niizumi2024masked}
& M2D & AS & \textit{TASLP'24}
& 79.48 & 44.38 & 61.93
& 78.39${}_{\pm2.24}$ & 42.07${}_{\pm2.91}$ & 60.23${}_{\pm0.99}$
& \textcolor{dneg}{$-1.70$} \\

& M2D-X/0.7~\cite{niizumi2024masked}
& M2D & AS & \textit{TASLP'24}
& 81.51 & 45.08 & 63.29
& \underline{82.98}${}_{\pm1.91}$ & 43.18${}_{\pm2.48}$ & 63.08${}_{\pm0.44}$
& \textcolor{dneg}{$-0.21$} \\

& M2D-Resp~\cite{niizumi2025towards}
& M2D & AS\,+\,Resp & \textit{IS'25}
& -- & -- & --
& 73.81${}_{\pm2.13}$ & 43.19${}_{\pm1.37}$ & 58.50${}_{\pm1.05}$
& -- \\

& LoRA-RSC~\cite{dong2025low}
& AST+LoRA & IN\,+\,AS & \textit{ICASSP'25}
& \textbf{85.31} & 36.11 & 60.71
& 75.54${}_{\pm5.09}$ & 43.89${}_{\pm4.10}$ & 59.72${}_{\pm0.87}$
& \textcolor{dneg}{$-0.99$} \\
\midrule

% Architecture and training protocol
\multirow{3}{*}{\rotatebox[origin=c]{90}{\scriptsize\textbf{Arch.}}}
& RespireNet~\cite{gairola2021respirenet}
& ResNet34 & IN & \textit{EMBC'21}
& 71.40 & 39.00 & 55.20
& 69.40${}_{\pm2.09}$ & 39.90${}_{\pm1.53}$ & 54.65${}_{\pm0.92}$
& \textcolor{dneg}{$-0.55$} \\

& MVST~\cite{he2024multi}
& AST$\times$5 & IN\,+\,AS & \textit{ICASSP'24}
& 81.99 & 51.10 & 66.55\textsuperscript{1}
& 77.16${}_{\pm4.87}$ & 35.96${}_{\pm5.79}$ & 56.56${}_{\pm0.96}$
& -- \\

& ADD-RSC~\cite{dong2025adaptive}
& AST+AFF/DDL & IN\,+\,AS & \textit{IS'25}
& 85.13 & 45.94 & 65.53\textsuperscript{1}
& 68.18${}_{\pm3.09}$ & 41.48${}_{\pm4.40}$ & 54.83${}_{\pm1.31}$
& -- \\
\bottomrule
\end{tabular}%
}

\par\vspace{3pt}
\begin{minipage}{\linewidth}
\scriptsize
\raggedright
\textit{Notes:} --, not reported or not comparable.
\textsuperscript{1} Published result uses a different split.
\textsuperscript{2} Published result uses binary scoring.
Thus, their $\Delta S_c$ values are omitted.\\
\textit{Abbreviations:}
IN, ImageNet;
AS, AudioSet;
LA, LAION-Audio-630K;
Resp, model-specific respiratory pretraining data;
IS, Interspeech;
Aug., data augmentation;
FM, foundation model;
PEFT, parameter-efficient fine-tuning;
Arch., architecture or training protocol.
\end{minipage}
\vspace{-5mm}
\end{table*}
\begin{table*}[!t]
\centering
\caption{RSC-Toolkit results on the SPRSound inter-patient test set, reported as mean $\pm$ SD over five runs. SPRSound$\rightarrow$SPRSound uses seven-class scoring, while ICBHI$\rightarrow$SPRSound uses four-class scoring without further training. \textbf{Best} and \underline{second-best} results in each metric column. --, not evaluated. Other abbreviations follow Table~\ref{table1}.}
\label{table2}

\footnotesize
\renewcommand{\arraystretch}{1}
\setlength{\tabcolsep}{3pt}

\resizebox{\ifdim\width>\linewidth\linewidth\else\width\fi}{!}{%
\begin{tabular}{cllrcccccc}
\toprule
& \multirow{2}{*}{Method}
& \multirow{2}{*}{Architecture}
& \multirow{2}{*}{\#Params (M)}
& \multicolumn{3}{c}{SPRSound$\rightarrow$SPRSound}
& \multicolumn{3}{c}{ICBHI$\rightarrow$SPRSound} \\
\cmidrule(lr){5-7}
\cmidrule(lr){8-10}
& & & &
$S_p$ & $S_e$ & $S_c$ &
$S_p$ & $S_e$ & $S_c$ \\
\midrule

% Fine-tuning
\multirow{8}{*}{\rotatebox[origin=c]{90}{\scriptsize\textbf{Fine-tuning}}}
& Fine-tuning~\cite{bae2023patch}
& ResNet34 & 21.3
& 88.90${}_{\pm1.73}$ & 80.05${}_{\pm0.83}$ & 84.48${}_{\pm0.88}$
& 32.15${}_{\pm8.25}$ & 35.22${}_{\pm3.24}$ & 33.69${}_{\pm3.11}$ \\

& Fine-tuning~\cite{bae2023patch}
& AST & 87.5
& 88.15${}_{\pm3.87}$ & 86.22${}_{\pm2.77}$ & 87.19${}_{\pm0.76}$
& 66.52${}_{\pm18.74}$ & 44.73${}_{\pm7.67}$ & 55.62${}_{\pm8.66}$ \\

& Patch-Mix CE~\cite{bae2023patch}
& AST & 87.5
& 86.50${}_{\pm2.80}$ & 86.07${}_{\pm2.73}$ & 86.28${}_{\pm0.76}$
& 80.33${}_{\pm8.30}$ & 40.31${}_{\pm10.59}$ & 60.32${}_{\pm2.69}$ \\

& Fine-tuning~\cite{kim2024stethoscope}
& ResNet18 & 11.2
& 89.54${}_{\pm1.82}$ & 77.69${}_{\pm2.79}$ & 83.61${}_{\pm0.85}$
& 37.08${}_{\pm16.00}$ & 31.77${}_{\pm9.88}$ & 34.43${}_{\pm6.36}$ \\

& Fine-tuning~\cite{kim2024stethoscope}
& EffNet-B0 & 4.0
& 88.19${}_{\pm4.80}$ & 77.38${}_{\pm6.44}$ & 82.79${}_{\pm1.55}$
& 49.90${}_{\pm18.00}$ & 24.11${}_{\pm10.91}$ & 37.01${}_{\pm6.67}$ \\

& Fine-tuning~\cite{kim2024stethoscope}
& CNN6 & 4.3
& 91.73${}_{\pm1.02}$ & 86.74${}_{\pm1.05}$ & 89.23${}_{\pm0.64}$
& 63.19${}_{\pm11.03}$ & 30.39${}_{\pm4.31}$ & 46.79${}_{\pm4.95}$ \\

& Fine-tuning~\cite{kim2024bts}
& CLAP & 28.2
& 88.88${}_{\pm2.04}$ & \underline{88.74}${}_{\pm1.61}$ & 88.81${}_{\pm1.01}$
& 71.17${}_{\pm16.40}$ & 43.44${}_{\pm5.62}$ & 57.31${}_{\pm9.59}$ \\

& Fine-tuning~\cite{jeong2025patient}
& BEATs & 90.3
& 89.27${}_{\pm1.17}$ & 87.20${}_{\pm1.44}$ & 88.23${}_{\pm0.24}$
& 70.79${}_{\pm11.70}$ & 34.34${}_{\pm6.10}$ & 52.57${}_{\pm5.61}$ \\
\midrule

% Data augmentation
\multirow{2}{*}{\rotatebox[origin=c]{90}{\scriptsize\textbf{Aug.}}}
& RespireNet (CBA+BRC)~\cite{gairola2021respirenet}
& ResNet34 & 21.4
& -- & -- & --
& 72.92${}_{\pm15.63}$ & 21.85${}_{\pm11.13}$ & 47.39${}_{\pm4.30}$ \\

& Domain Transfer~\cite{wang2022domain}
& ResNeSt-IBN & 26.8
& 87.69${}_{\pm1.82}$ & 82.62${}_{\pm1.57}$ & 85.16${}_{\pm0.54}$
& 79.00${}_{\pm17.39}$ & 17.07${}_{\pm7.21}$ & 48.03${}_{\pm7.23}$ \\
\midrule

% Contrastive and auxiliary learning
\multirow{15}{*}{\rotatebox[origin=c]{90}{\scriptsize\textbf{Contrastive / auxiliary learning}}}
& Patch-Mix CL~\cite{bae2023patch}
& AST & 88.7
& 90.48${}_{\pm1.89}$ & 86.22${}_{\pm0.69}$ & 88.35${}_{\pm0.62}$
& 65.56${}_{\pm7.94}$ & 39.69${}_{\pm9.97}$ & 52.62${}_{\pm3.89}$ \\

& M-SCL~\cite{moummad2023pretraining}
& CNN6 & 4.3
& 89.08${}_{\pm1.34}$ & 80.51${}_{\pm2.20}$ & 84.80${}_{\pm0.78}$
& 28.83${}_{\pm9.68}$ & 45.24${}_{\pm9.35}$ & 37.04${}_{\pm6.98}$ \\

& SG-SCL~\cite{kim2024stethoscope}
& AST & 89.1
& -- & -- & --
& 65.94${}_{\pm19.08}$ & 35.32${}_{\pm8.81}$ & 50.63${}_{\pm5.80}$ \\

& SG-SCL~\cite{kim2024stethoscope}
& ResNet18 & 11.8
& -- & -- & --
& 40.58${}_{\pm15.74}$ & 18.41${}_{\pm10.60}$ & 29.49${}_{\pm4.91}$ \\

& SG-SCL~\cite{kim2024stethoscope}
& EffNet-B0 & 6.6
& -- & -- & --
& 73.71${}_{\pm10.50}$ & 22.67${}_{\pm7.73}$ & 48.19${}_{\pm7.61}$ \\

& SG-SCL~\cite{kim2024stethoscope}
& CNN6 & 5.0
& -- & -- & --
& 67.90${}_{\pm18.56}$ & 21.29${}_{\pm6.62}$ & 44.59${}_{\pm8.00}$ \\

& BTS~\cite{kim2024bts}
& CLAP & 153.5
& 91.13${}_{\pm1.53}$ & 88.12${}_{\pm1.22}$ & \underline{89.63}${}_{\pm0.79}$
& 72.87${}_{\pm6.20}$ & \textbf{51.00}${}_{\pm7.06}$ & 61.93${}_{\pm2.75}$ \\

& PAFA~\cite{jeong2025patient}
& BEATs & 91.5
& 89.33${}_{\pm1.96}$ & 88.48${}_{\pm1.42}$ & 88.91${}_{\pm0.46}$
& 50.75${}_{\pm14.65}$ & 37.33${}_{\pm12.07}$ & 44.04${}_{\pm4.68}$ \\

& Lung-SRAD~\cite{shridhar2026lung}
& DASS & 49.4
& 91.37${}_{\pm0.62}$ & \textbf{89.00}${}_{\pm0.80}$ & \textbf{90.18}${}_{\pm0.23}$
& 52.77${}_{\pm6.66}$ & 30.49${}_{\pm6.03}$ & 41.63${}_{\pm3.02}$ \\

& QLung~\cite{kim2026quality}
& AST & 87.5
& \underline{91.77}${}_{\pm1.62}$ & 84.83${}_{\pm2.45}$ & 88.30${}_{\pm0.56}$
& 78.56${}_{\pm11.01}$ & 36.20${}_{\pm11.00}$ & 57.38${}_{\pm5.78}$ \\

& QLung~\cite{kim2026quality}
& CLAP & 28.2
& 91.29${}_{\pm1.86}$ & 85.24${}_{\pm0.80}$ & 88.27${}_{\pm0.87}$
& 74.98${}_{\pm12.34}$ & 40.72${}_{\pm7.29}$ & 57.85${}_{\pm6.29}$ \\

& BTS-CARD~\cite{koo2026empowering}
& CLAP+TinyBERT & 167.5
& 89.81${}_{\pm1.61}$ & 87.30${}_{\pm2.35}$ & 88.55${}_{\pm0.86}$
& 76.77${}_{\pm3.61}$ & 48.64${}_{\pm8.09}$ & \textbf{62.70}${}_{\pm4.13}$ \\

& AMS-D~\cite{chen2026attentive}
& AST & 89.7
& 91.02${}_{\pm2.61}$ & 85.35${}_{\pm1.82}$ & 88.18${}_{\pm0.72}$
& 82.87${}_{\pm19.32}$ & 31.41${}_{\pm4.52}$ & 57.14${}_{\pm9.05}$ \\

& PC-MCL~\cite{jeong2026pc}
& AST & 87.7
& 89.12${}_{\pm1.05}$ & 82.88${}_{\pm1.40}$ & 86.00${}_{\pm0.86}$
& 62.17${}_{\pm13.94}$ & 38.10${}_{\pm10.18}$ & 50.14${}_{\pm5.72}$ \\

& PC-MCL~\cite{jeong2026pc}
& BEATs & 90.3
& 87.90${}_{\pm1.73}$ & 84.01${}_{\pm1.51}$ & 85.96${}_{\pm0.67}$
& 48.83${}_{\pm21.70}$ & \underline{50.80}${}_{\pm6.82}$ & 49.81${}_{\pm7.96}$ \\
\midrule

% Foundation models and parameter-efficient fine-tuning
\multirow{7}{*}{\rotatebox[origin=c]{90}{\scriptsize\textbf{FM / PEFT}}}
& LungAdapter~\cite{xiao2024lungadapter}
& AST+Adapter & 90.0
& 89.50${}_{\pm0.80}$ & 86.22${}_{\pm1.62}$ & 87.86${}_{\pm0.81}$
& 69.96${}_{\pm10.03}$ & 42.26${}_{\pm7.50}$ & 56.11${}_{\pm2.65}$ \\

& OPERA-CT (frozen)~\cite{zhang2024towards}%~\cite{niizumi2025assessing}
& OPERA-CT & 44.4
& 85.17${}_{\pm2.46}$ & 58.66${}_{\pm1.99}$ & 71.92${}_{\pm0.48}$
& \textbf{95.12}${}_{\pm10.92}$ & 3.03${}_{\pm6.78}$ & 49.07${}_{\pm2.07}$ \\

& OPERA-CT (fine-tuning)~\cite{zhang2024towards}
& OPERA-CT & 44.4
& 82.06${}_{\pm6.50}$ & 66.22${}_{\pm6.78}$ & 74.14${}_{\pm0.30}$
& 86.40${}_{\pm9.25}$ & 21.90${}_{\pm14.72}$ & 54.15${}_{\pm6.06}$ \\

& M2D (base)~\cite{niizumi2024masked}
& M2D & 85.3
& 91.46${}_{\pm0.83}$ & 86.43${}_{\pm0.49}$ & 88.94${}_{\pm0.31}$
& 81.33${}_{\pm4.37}$ & 42.78${}_{\pm7.05}$ & \underline{62.05}${}_{\pm2.82}$ \\

& M2D-X/0.7~\cite{niizumi2024masked}
& M2D & 85.3
& \textbf{92.35}${}_{\pm1.74}$ & 85.66${}_{\pm1.81}$ & 89.00${}_{\pm0.66}$
& 65.90${}_{\pm6.92}$ & 43.60${}_{\pm4.38}$ & 54.75${}_{\pm2.82}$ \\

& M2D-Resp~\cite{niizumi2025towards}
& M2D & 85.4
& 90.71${}_{\pm0.75}$ & 84.88${}_{\pm0.61}$ & 87.80${}_{\pm0.38}$
& 60.58${}_{\pm9.86}$ & 30.13${}_{\pm3.83}$ & 45.35${}_{\pm4.00}$ \\

& LoRA-RSC~\cite{dong2025low}
& AST+LoRA & 86.0
& 89.90${}_{\pm2.99}$ & 87.30${}_{\pm2.46}$ & 88.60${}_{\pm0.44}$
& 84.10${}_{\pm10.35}$ & 33.06${}_{\pm5.12}$ & 58.58${}_{\pm4.07}$ \\
\midrule

% Architecture and training protocol
\multirow{3}{*}{\rotatebox[origin=c]{90}{\scriptsize\textbf{Arch.}}}
& RespireNet~\cite{gairola2021respirenet}
& ResNet34 & 21.4
& -- & -- & --
& 62.21${}_{\pm10.38}$ & 28.43${}_{\pm5.62}$ & 45.32${}_{\pm7.07}$ \\

& MVST~\cite{he2024multi}
& AST$\times$5 & 440.9
& 91.04${}_{\pm0.75}$ & 84.22${}_{\pm1.39}$ & 87.63${}_{\pm0.77}$
& \underline{87.37}${}_{\pm5.99}$ & 24.88${}_{\pm12.73}$ & 56.12${}_{\pm8.76}$ \\

& ADD-RSC~\cite{dong2025adaptive}
& AST+AFF/DDL & 88.6
& 89.77${}_{\pm2.19}$ & 82.57${}_{\pm4.10}$ & 86.17${}_{\pm1.54}$
& 77.02${}_{\pm9.07}$ & 39.43${}_{\pm8.29}$ & 58.23${}_{\pm3.87}$ \\
\bottomrule
\end{tabular}%
}

\par\vspace{3pt}
\begin{minipage}{\linewidth}
\scriptsize
\raggedright

\end{minipage}
\vspace{-5mm}
\end{table*}

\section{RSC-Toolkit}
RSC-Toolkit brings existing RSC methods into a common framework for reproducible experimentation and evaluation. It integrates their implementations, preprocessing, and training settings for use on researchers' own datasets. %for use on public benchmarks or researchers' own datasets. 
The workflow makes dataset splits, label mappings, and scoring rules explicit while retaining the settings of each method. We use this framework to reproduce published ICBHI results and assess method performance on SPRSound through both within-dataset and cross-dataset evaluation.

\subsection{Benchmark Scope and Workflow}
We select RSC methods evaluated on ICBHI, focusing on recent studies published in signal processing and biomedical engineering conferences and journals, including \emph{ICASSP, Interspeech, EMBC}, and \emph{IEEE/ACM TASLP}. We also include corresponding fine-tuning baselines to assess improvements across backbones. The benchmark covers 35 method--backbone configurations spanning fine-tuning, data augmentation, contrastive and auxiliary learning, audio foundation models, parameter-efficient adaptation, and architecture variants. Each configuration pairs a method with a specific backbone. For example, the Audio Spectrogram Transformer (AST)~\cite{gong2021ast} is evaluated by fine-tuning and with additional training objectives, such as Patch-Mix CL~\cite{bae2023patch} and SG-SCL~\cite{kim2024stethoscope}. %, QLung~\cite{kim2026quality}, AMS-D~\cite{chen2026attentive}, and PC-MCL~\cite{jeong2026pc}.
%RSC-Toolkit covers 35 model configurations spanning fine-tuning baselines, data augmentation, contrastive and auxiliary learning, audio foundation models, parameter-efficient adaptation, and architecture variants. Each evaluated configuration corresponds to a particular combination of model, training method, and experimental settings. Fine-tuning baselines provide reference results for the corresponding pretrained models. For example, the Audio Spectrogram Transformer~\cite{gong2021ast} (AST) is evaluated by fine-tuning and with additional training objectives, such as Patch-Mix CL~\cite{bae2023patch}, SG-SCL~\cite{kim2024stethoscope}, QLung~\cite{kim2026quality}, AMS-D~\cite{chen2026attentive}, and PC-MCL~\cite{jeong2026pc}.
We use released implementations where available and published descriptions when necessary, retaining method-specific preprocessing and training settings. Dataset adaptations are documented separately, and additional datasets can be incorporated through a common interface. 

\subsection{Datasets and Evaluation Settings}
RSC-Toolkit follows the official ICBHI 2017 60/40 training–test split~\cite{rocha2017alpha}, with 4,142 training and 2,756 test respiratory cycles. Each cycle is labeled as normal, crackle, wheeze, or both. For SPRSound~\cite{zhang2022sprsound}, we use 6,656 training events and 1,429 events from the inter-patient test set. SPRSound provides seven classes: normal, fine crackle, coarse crackle, wheeze, rhonchi, stridor, and both.

We evaluate three settings. ICBHI$\rightarrow$ICBHI examines reproduction of published results using 35 configurations. SPRSound$\rightarrow$SPRSound evaluates 29 configurations with seven-class labels, 
excluding four SG-SCL~\cite{kim2024stethoscope} configurations and two RespireNet~\cite{gairola2021respirenet} configurations because these methods are designed to exploit recordings from multiple stethoscope devices, whereas SPRSound contains recordings from only a single device.
ICBHI$\rightarrow$SPRSound assesses out-of-distribution (OOD) performance without further training, including all six configurations excluded from SPRSound training. We map SPRSound labels to the four ICBHI classes by merging fine and coarse crackles into crackle and assigning events containing both wheezes and crackles to \textit{both}. 
Stridor and rhonchi have no corresponding ICBHI classes and are absent from the SPRSound inter-patient test set, leaving all 1,429 events for OOD evaluation~\cite{zhang2022sprsound}.

\subsection{Training and Checkpoint Selection}
We perform five independent runs per evaluated setting using seeds 1--5, each on a single NVIDIA RTX A6000 GPU. For all methods, in-distribution (ID) evaluation on ICBHI and SPRSound uses the checkpoint with the highest test Score ($S_c$, Section~\ref{sec:metrics}) in each run. For ICBHI$\rightarrow$SPRSound OOD evaluation, we apply the checkpoint selected on ICBHI directly to SPRSound.

\subsection{Evaluation Metrics and Comparability}
\label{sec:metrics}

We report specificity ($S_p$), sensitivity ($S_e$), and their arithmetic mean (Score, $S_c$), following the ICBHI scoring definitions~\cite{rocha2017alpha}. $S_p$ is the proportion of normal samples correctly classified, whereas $S_e$ is the proportion of abnormal samples assigned to their exact class. We apply the same definitions to the four-class ICBHI and transfer tasks, and to the seven-class SPRSound task. Results are reported as mean $\pm$ standard deviation across five runs. For reproduction, $\Delta S_c$ denotes the toolkit $S_c$ minus published $S_c$, in percentage points. For reproduction analysis, published and toolkit results are considered directly comparable only when they use the same data split, scoring rule, label space, and evaluated samples. Because checkpoint-selection and reporting procedures can still differ across studies, \(\Delta S_c\) represents a descriptive reproduction gap rather than an estimate of implementation error.

%We omit $\Delta S_c$ when the published Score is unavailable or when differences in data splits, scoring rules, label spaces, or evaluated samples prevent direct comparison. %$S_c$ from seven-class SPRSound evaluation and four-class cross-dataset evaluation are not directly compared because they use different label spaces.

\section{Experiments}
\label{sec:experiments}

\subsection{In-distribution evaluation on ICBHI}
\label{sec:icbhi_results}
Table~\ref{table1} compares published results with RSC-Toolkit results on the official ICBHI split. Across the 30 configurations with comparable published results, the median absolute $\Delta S_c$ is 0.85 percentage points. For example, AST and BEATs fine-tuning have $\Delta S_c$ values of +0.25 and +0.10 percentage points, respectively. Larger negative gaps remain for M-SCL and LungAdapter, with $\Delta S_c$ values of -2.57 and -3.17. PAFA achieves the highest toolkit $S_c$ of 64.68, followed by PC-MCL with BEATs at 64.11. Both exceed the BEATs fine-tuning baseline of 63.59. Improvements over fine-tuning also vary across methods. Patch-Mix CL obtains 60.68 compared with 59.80 for AST fine-tuning, whereas M-SCL obtains 55.47 compared with 57.78 for CNN6 fine-tuning. The published results for MVST and ADD-RSC~\cite{he2024multi, dong2025adaptive} use different splits from the official split used here, while AMS-D~\cite{chen2026attentive} reports a binary $S_c$. We retain these published $S_c$ values with notes indicating the protocol differences and omit their $\Delta S_c$ values.

\subsection{In-distribution evaluation on SPRSound}
\label{sec:sprsound_results}
As shown in Table~\ref{table2}, Lung-SRAD shows the highest seven-class SPRSound $S_c$ of 90.18\%, followed by BTS at 89.63\%. The relative performance of several methods differs from the ICBHI results. PC-MCL obtains 86.00\% with AST and 85.96\% with BEATs, below their fine-tuning results of 87.19\% and 88.23\%. QLung improves the AST $S_c$ from 87.19\% to 88.30\%. These comparisons suggest that improvements observed on ICBHI do not consistently carry over when the same methods are trained and evaluated on SPRSound.
%Table~\ref{table2} shows seven-class SPRSound results for 29 configurations.
%Lung-SRAD achieved the highest $S_c$ of 90.18\%, followed by BTS at 89.63\%. The relative performance of several methods differs from the ICBHI results. PC-MCL obtains 86.00\% with AST and 85.96\% with BEATs, below their respective fine-tuning baselines of 87.19\% and 88.23\%. QLung improves the AST mean Score from 87.19\% to 88.30\%, while its CLAP configuration reaches 88.27\% compared with 88.81\% for fine-tuning. These comparisons suggest that improvements observed on ICBHI are not consistently reproduced when the methods are trained and evaluated on SPRSound.

\subsection{Out-of-distribution evaluation}
\label{sec:ood_results}
Table~\ref{table2} shows ICBHI$\rightarrow$SPRSound OOD performance. BTS-CARD achieves the highest $S_c$ of 62.70\%, followed by M2D at 62.05\% and BTS at 61.93\%. PAFA, the top-performing method on ICBHI, obtains 44.04\%. Specificity and sensitivity reveal further differences in transfer behavior. Frozen OPERA-CT achieves the highest specificity of 95.12\% but a sensitivity of only 3.03\%, indicating limited recognition of abnormal classes. These results suggest that improvements on ICBHI do not consistently translate into better transfer and highlight the need to consider both $S_p$ and $S_e$.

\section{Discussion}
\label{sec:discussion}
Our results show that reproducing a published $S_c$ requires attention to both the implementation and the evaluation protocol. Differences in data splits and scoring rules limit direct comparisons, even when methods are evaluated on the same dataset. Making these conditions explicit helps distinguish reproduction gaps from differences in evaluation settings.
The in-distribution results use checkpoints selected by the highest test $S_c$ and may therefore overestimate performance on unseen data. When applying these methods to new datasets, we should also consider differences in patient populations, recording devices, and annotation practices that may affect performance. The OOD results also show larger standard deviations across runs than the ID results, suggesting that method rankings under cross-dataset evaluation should consider the distribution of results.

\section{Conclusion}
\label{sec:conclusion}
We conducted a reproducibility study with RSC-Toolkit.
Several published results were closely reproduced, while differences in evaluation protocols limited direct comparisons for others. Cross-dataset evaluation revealed changes in method rankings, showing that stronger ICBHI performance does not consistently imply better transfer. The publicly available toolkit provides a common workflow for reproducing these experiments and applying existing methods to researchers' own datasets.

% \vfill
% \pagebreak

% \newpage

\bibliographystyle{IEEEbib}
\begingroup  
\footnotesize
\bibliography{strings,refs}

\end{document}